\documentclass[aip,pop,preprint,onecolumn,superscriptaddress]{revtex4-2}
\usepackage[T1]{fontenc}
\usepackage{amsmath,amssymb}
\usepackage{graphicx}
\usepackage{booktabs}
\usepackage{xcolor}
\usepackage{colortbl}
\usepackage{float}

\definecolor{regDW}{RGB}{214,228,250}
\definecolor{regTR}{RGB}{218,240,214}
\definecolor{regIC}{RGB}{250,218,214}
\usepackage[colorlinks=true,linkcolor=blue!50!black,citecolor=blue!50!black,urlcolor=blue]{hyperref}
\newcommand{\NumNGrid}{\ensuremath{28}}
\newcommand{\NumNControls}{\ensuremath{5}}

\newcommand{\NumfIRange}{\ensuremath{0.00\text{--}0.99}}
\newcommand{\NumPhaseRange}{\ensuremath{0.26\text{--}1.44}}

\newcommand{\NumOverviewfIDW}{\ensuremath{0.00}}
\newcommand{\NumOverviewfIMIX}{\ensuremath{0.36}}
\newcommand{\NumOverviewfIIC}{\ensuremath{0.96}}
\newcommand{\NumLinPhaseDW}{\ensuremath{0.3\text{--}0.5}}

\newcommand{\NumFitA}{\ensuremath{1.04}}
\newcommand{\NumFitBeta}{\ensuremath{0.76}}
\newcommand{\NumFitP}{\ensuremath{2.05}}

\newcommand{\NumFluxConcDW}{\ensuremath{5.0\text{--}6.2}}

\newcommand{\NumFluxConcIC}{\ensuremath{6.2\text{--}7.0}}

\newcommand{\NumOnCoreDW}{\ensuremath{98\text{--}99}}

\newcommand{\NumOnCoreMIX}{\ensuremath{88\text{--}96}}

\newcommand{\NumOnCoreIC}{\ensuremath{74\text{--}89}}

\newcommand{\NumOnCoreShiftAll}{\ensuremath{64\text{--}82}}

\newcommand{\NumRidgeEdgeLowfI}{\ensuremath{0.20}}

\newcommand{\NumBSVxOneDW}{\ensuremath{0.008}}

\newcommand{\NumBSVxOneIC}{\ensuremath{0.088}}

\newcommand{\NumScC}{\ensuremath{1.15}}

\newcommand{\NumScRmsPct}{\ensuremath{18}}

\newcommand{\NumScCorr}{\ensuremath{-0.02\text{--}0.34}}

\newcommand{\NumTrackDt}{\ensuremath{0.12}}

\newcommand{\NumFsSMedDW}{\ensuremath{0.77}}
\newcommand{\NumFsSMedMIX}{\ensuremath{0.64}}
\newcommand{\NumFsSMedIC}{\ensuremath{0.52}}

\newcommand{\NumPRNTracers}{\ensuremath{100\,000}}

\newcommand{\NumRetTauRDW}{\ensuremath{0.9}}

\newcommand{\NumRetKeptDW}{\ensuremath{8}}

\newcommand{\NumRetTauRMix}{\ensuremath{1.8}}

\newcommand{\NumRetTauRIC}{\ensuremath{2.3}}

\newcommand{\NumBudGradShareDW}{\ensuremath{0.90}}
\newcommand{\NumBudDiffShareDW}{\ensuremath{0.09}}
\newcommand{\NumBudDiffShare}{\ensuremath{0.62\text{--}0.68}}

\newcommand{\NumExdxmtwoIC}{\ensuremath{5.8}}
\newcommand{\NumExdxptwoDW}{\ensuremath{1.8}}
\newcommand{\NumExdxptwoIC}{\ensuremath{7.2}}
\newcommand{\NumExdxmtwoDWAbs}{\ensuremath{3.1}}

\newcommand{\NumExTauAbsIC}{\ensuremath{104}}

\newcommand{\NumDiffLenDW}{\ensuremath{1.8}}
\newcommand{\NumDiffLenIC}{\ensuremath{1.4}}
\newcommand{\NumRetLMed}{\ensuremath{4.1\text{--}6.4}}
\newcommand{\NumFpEntrShare}{\ensuremath{39\text{--}53}}

\newcommand{\NumFpEntrShareKlo}{\ensuremath{32\text{--}43}}
\newcommand{\NumFpEntrShareKhi}{\ensuremath{41\text{--}93}}
\newcommand{\NumEntrAreaDW}{\ensuremath{55}}
\newcommand{\NumEntrAreaRest}{\ensuremath{33\text{--}39}}

\newcommand{\NumThRatioMed}{\ensuremath{1.7}}

\newcommand{\NumIsoDxBlob}{\ensuremath{52}}
\newcommand{\NumIsoDxPlasma}{\ensuremath{54}}
\newcommand{\NumIsoROne}{\ensuremath{0.72}}
\newcommand{\NumIsoTauR}{\ensuremath{2440}}

\newcommand{\vE}{\mathbf{v}_E}
\providecommand{\ack}[1]{\section*{Acknowledgments}#1}
\providecommand{\data}[1]{\section*{Data availability}#1}

\begin{document}

\title{Lagrangian tracking of plasma blobs from drift-wave to interchange scrape-off-layer turbulence}
\author{K. Lim}
\email[Author to whom correspondence should be addressed: ]{kyungtak.lim@ntu.edu.sg}
\affiliation{School of Physical and Mathematical Sciences,
Nanyang Technological University, Singapore 637371}
\author{L. S. Chan}
\affiliation{School of Physical and Mathematical Sciences,
Nanyang Technological University, Singapore 637371}
\author{F. Xing}
\affiliation{School of Physical and Mathematical Sciences,
Nanyang Technological University, Singapore 637371}
\author{X. Garbet}
\affiliation{School of Physical and Mathematical Sciences,
Nanyang Technological University, Singapore 637371}
\affiliation{CEA, IRFM, F-13108 Saint-Paul-lez-Durance, France}
\author{J. C. Huang}
\affiliation{School of Physical and Mathematical Sciences,
Nanyang Technological University, Singapore 637371}
\author{K. Li}
\affiliation{School of Physical and Mathematical Sciences,
Nanyang Technological University, Singapore 637371}
\affiliation{College of Computing and Data Science,
Nanyang Technological University, Singapore 639798}
\author{H. Mao}
\affiliation{School of Physical and Mathematical Sciences,
Nanyang Technological University, Singapore 637371}
\author{Z. Qu}
\affiliation{School of Physical and Mathematical Sciences,
Nanyang Technological University, Singapore 637371}
\author{A. Shaa}
\affiliation{School of Physical and Mathematical Sciences,
Nanyang Technological University, Singapore 637371}
\author{C. G. Wan}
\affiliation{School of Physical and Mathematical Sciences,
Nanyang Technological University, Singapore 637371}
\author{Y. Zhang}
\affiliation{School of Physical and Mathematical Sciences,
Nanyang Technological University, Singapore 637371}

\begin{abstract}
The retention and radial transport of plasma within blobs in the scrape-off layer (SOL) are investigated using Lagrangian tracers advected by the $E\times B$ flow in two-dimensional, flux-driven, drift-reduced fluid simulations ranging from drift-wave (DW)-dominated to interchange (IC)-dominated turbulence. In both regimes, density blobs persist for several eddy times while exchanging plasma with their surroundings. In DW-dominated turbulence, blobs propagate relative to the plasma, losing half their initial plasma within approximately one eddy time without transporting it outward. In contrast, IC blobs retain half their initial plasma for approximately two eddy times and carry it outward, while strain and diffusion lead to plasma exchange. In IC-dominated turbulence, newly entrained plasma accounts for about $40\%$ of the blob-associated radial flux at the reference detection threshold, whereas rotationally coherent vortices contribute little to radial transport. A reduced model combining relative pattern motion and mixing due to strain and diffusion captures the regime dependence of plasma retention, although it systematically underestimates retention times. These results demonstrate that outward blob propagation does not necessarily imply outward transport of the plasma initially contained within blobs.
\end{abstract}

\maketitle

\section{Introduction}\label{sec:intro}
Cross-field transport in the scrape-off layer (SOL) of magnetically confined plasmas is characterized by intermittent filaments of enhanced density and temperature, known as blobs \citep{Krasheninnikov2001,Zweben2007,Krasheninnikov2008,DIppolito2011,Garcia2009}. Their radial propagation contributes to SOL broadening and plasma-wall interactions \citep{Bisai2005,MilitelloOmotani2016}. Blobs are commonly studied in experiments and simulations by analyzing density fluctuation statistics and tracking individual structures \citep{Garcia2012,Fuchert2014,Walkden2016,Nespoli2017,Decristoforo2020}, with their size, lifetime and velocity compared with theoretical scaling laws \citep{Myra2006, Omotani2016}.

However, a propagating density blob does not necessarily transport the plasma it initially contains. A blob can persist while continuously exchanging plasma with its surroundings. Diffusion and sheath losses change the plasma density, while radial motion across the mean density gradient changes its fluctuation relative to the local background. Tracking density blobs alone therefore cannot determine how long they retain their initial plasma and how far they transport it.

Similar behavior has been observed in geophysical flows, where ocean eddies can persist longer than they retain their initial fluid \citep{Denes2021}, and rotationally coherent vortices contribute relatively little to large-scale transport \citep{Haller2016LAVD,AbernatheyHaller2018}. In SOL plasmas, internal rotation and finite Larmor radius effects can enhance the coherence of isolated blobs \citep{Myra2004,Madsen2011}, whereas drift waves can reduce their radial propagation \citep{Angus2012,Varennes2024}. Lagrangian methods have also been used to study coherent structures, transport barriers and particle dispersion in plasma turbulence \citep{Bos2008,Padberg2007,DiGiannatale2018,Kadoch2022, Gheorghiu2024}. Despite these studies, it remains unclear how long propagating density blobs retain their initial plasma and how far they transport it in different turbulence regimes.

In this work, we investigate plasma retention and radial transport within density blobs using Lagrangian tracers advected by the $E\times B$ flow in two-dimensional SOL simulations ranging from drift-wave (DW)-dominated to interchange (IC)-dominated turbulence. We compare density-based and flow-based detection methods and examine blob lifetimes, plasma retention and radial displacement. We further quantify the radial flux carried by retained and newly entrained plasma and develop a reduced model of plasma retention. These analyses distinguish the propagation of density blobs from the transport of their initial plasma.

The paper is organized as follows. Section~\ref{sec:model} introduces the model and theoretical framework. Section~\ref{sec:methods} describes the simulations and Lagrangian diagnostics. Section~\ref{sec:results} presents the motion of blobs, the retention of their plasma, its density evolution and radial flux and the prediction of retention, followed by conclusions in Section~\ref{sec:discussion}.

\section{Model and theoretical framework}\label{sec:model}
We consider the two-dimensional, flux-driven, drift-reduced fluid model of SOL turbulence implemented in TOKAM2D \citep{Sarazin1998,Ghendrih2022}. The model evolves the plasma density $n$ and electrostatic potential $\phi$ in the radial–poloidal plane $(x,y)$. The governing equations are
\begin{align}
\partial_t n+\vE\cdot\nabla n
&=D_n\nabla_\perp^2n-\sigma_{nn}n
+\sigma_{n\phi}\phi+\mathcal S,
\label{eq:n}\\
\partial_t W+\vE\cdot\nabla W
&=D_\phi\nabla_\perp^2W
+\sigma_{\phi\phi}\phi-\sigma_{\phi n}n
-g\partial_y n,
\label{eq:w}
\end{align}
where $W=\nabla_\perp^2\phi$ is the vorticity, $\nabla_\perp^2=\partial_x^2+\partial_y^2$ and $\vE=(-\partial_y\phi,\partial_x\phi)$ is the incompressible $E\times B$ velocity. The coefficients $D_n$ and $D_\phi$ describe density diffusion and vorticity dissipation, $\mathcal S$ is the density source and $g$ controls the curvature drive. The sheath response includes the density loss $\sigma_{nn}$, potential damping $\sigma_{\phi\phi}$ and density--potential coupling through $\sigma_{n\phi}$ and $\sigma_{\phi n}$. Time and perpendicular lengths are normalized to the inverse ion gyrofrequency $\Omega_i^{-1}$ and the ion sound gyroradius $\rho_s$, respectively. Velocities are normalized to the ion sound speed $c_s=\rho_s\Omega_i$.

The sheath coupling allows DW instabilities to develop in the presence of a mean density gradient \citep{HasegawaWakatani1983}, whereas curvature drives IC instabilities when $g\partial_x\bar n<0$, with $\bar n(x)$ the time- and poloidally averaged density. In the main parameter scan, all four sheath coefficients are set to $\sigma$, yielding $\sigma(\phi-n)$ in both equations, where the density coupling in Eq.~\eqref{eq:w} acts only on the poloidally varying components ($k_y\ne0$). For $g=0$, the model recovers Hasegawa--Wakatani-type DW dynamics, with $\sigma$ controlling the adiabatic response \citep{HasegawaWakatani1983}. In the IC-only simulations, the density--potential coupling is removed by setting $\sigma_{n\phi}=\sigma_{\phi n}=0$, while retaining $\sigma_{nn}=\sigma_{\phi\phi}=\sigma$. A Gaussian density source centered at $x=0$ sustains the mean density profile, and the equations are solved pseudo-spectrally on a doubly periodic domain. The model assumes isothermal plasmas, the Boussinesq approximation and a linearized sheath response, limiting direct quantitative comparison with experiments.

\subsection{Instabilities and turbulence regimes}
\label{sec:regime}
\begin{figure}[hbtp]
\centering
\includegraphics[width=\textwidth]{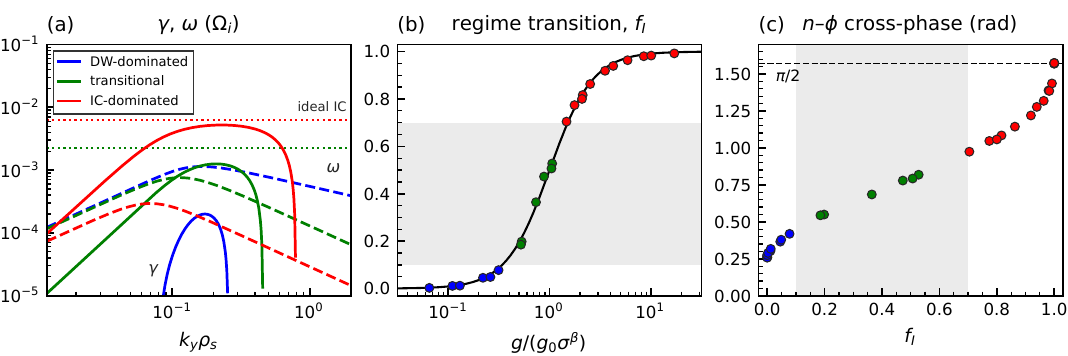}
\caption{Transition from DW- to IC-dominated turbulence. (a) Linear growth rate $\gamma$ (solid) and frequency $\omega$ (dashed) against $k_y$ for the DW-dominated ($g=0$), transitional ($g=5\times10^{-4}$) and IC-dominated ($g=4\times10^{-3}$) states at $\sigma=6.1\times10^{-5}$, with the ideal IC growth rate (dotted). (b) Saturated interchange-drive fraction $f_I$ versus $g/(g_0\sigma^\beta)$ and its fitted curve. (c) Magnitude of the density--potential cross-phase versus $f_I$. Points show the scan runs, spanning $\sigma=1.5$--$24\times10^{-5}$, together with the IC-only simulations in (c), and are colored by turbulence regime. Grey shading marks the transitional range.}
\label{fig:regime}
\end{figure}

Linearizing Eqs.~\eqref{eq:n} and~\eqref{eq:w} about a fixed density gradient $n_0'=dn_0/dx$, we consider perturbations proportional to $\exp[i(k_xx+k_yy)+\lambda t]$, with $k_\perp^2=k_x^2+k_y^2$. The growth rate and oscillation frequency are given by $\gamma=\mathrm{Re}(\lambda)$ and $\omega=|\mathrm{Im}(\lambda)|$, respectively. In the ideal IC limit ($\sigma=D_n=D_\phi=0$), the dispersion relation reduces to $\gamma^2=-gn_0'k_y^2/k_\perp^2$. As shown in Fig.~\ref{fig:regime}(a), increasing the curvature drive increases the growth rate towards the ideal IC limit while reducing the oscillation frequency.

To identify the dominant instability in nonlinear turbulence, we consider the energy transfers associated with curvature and sheath coupling. Multiplying Eq.~\eqref{eq:w} by $-\phi$ and integrating over the domain gives an energy balance whose drive terms are
\begin{align}
\mathcal T_g
&=g\int\phi\,\partial_y n\,d^2x
=g\int\tilde n\,v_{E,x}\,d^2x,
\label{eq:tcurv}
\intertext{and}
\mathcal T_\sigma
&=\sigma_{\phi n}\int\phi n\,d^2x,
\label{eq:tsh}
\end{align}
where $\tilde n=n-\bar n$ is the density fluctuation and $v_{E,x}=-\partial_y\phi$ is the radial $E\times B$ velocity. The curvature transfer $\mathcal T_g$ is proportional to the radial particle flux, while $\mathcal T_\sigma$ describes the energy transfer from density--potential coupling. The full energy balance also includes energy losses due to sheath damping and vorticity dissipation. To characterize the turbulence regime, we evaluate $\mathcal T_g$ and $\mathcal T_\sigma$ using the poloidally varying components ($k_y\ne0$) and define the interchange-drive fraction as
\begin{equation}
f_I=
\frac{\langle \mathcal T_g\rangle}
{\langle \mathcal T_g\rangle+
 \langle \mathcal T_\sigma\rangle},
\label{eq:interchange_fraction}
\end{equation}
where $\langle\cdot\rangle$ denotes a time average in the saturated state. By construction, $f_I=0$ for $g=0$ and $f_I=1$ in the IC-only simulations.

Across the main parameter scan, $f_I$ varies over $\NumfIRange$, increasing with $g$ and decreasing with $\sigma$. Figure~\ref{fig:regime}(b) shows that this dependence is well described by the empirical scaling
\begin{equation}
f_I=\left[1+\left(\frac{g_0\sigma^\beta}{g}\right)^p\right]^{-1},
\label{eq:fI_fit}
\end{equation}
with fitted coefficients $g_0=\NumFitA$, $\beta=\NumFitBeta$ and $p=\NumFitP$. Figure~\ref{fig:regime}(c) shows that the density--potential cross-phase increases with $f_I$ over $\NumPhaseRange$ rad and approaches $\pi/2$ in the IC-only simulations. Based on $f_I$, we classify the simulations into DW-dominated ($f_I<0.1$), transitional ($0.1\le f_I<0.7$) and IC-dominated ($f_I\ge0.7$, including the IC-only simulations) turbulence regimes.

\subsection{Structure and motion of density blobs}
\label{sec:flowtheory}
The flow structure associated with density blobs depends on the density--potential cross-phase. Linearizing Eq.~\eqref{eq:n} with equal sheath coefficients gives
\begin{equation}
(\lambda+\sigma+D_nk_\perp^2)\,\hat n=(\sigma+ik_yn_0')\,\hat\phi,
\label{eq:lin_density}
\end{equation}
where $\hat n$ and $\hat\phi$ are the perturbation amplitudes. The term $ik_yn_0'\hat\phi$ describes radial $E\times B$ advection of the equilibrium density gradient. The density--potential cross-phase is therefore given by
\begin{equation}
\alpha=\arg\frac{\hat\phi}{\hat n}
=\arg\frac{\lambda+\sigma+D_nk_\perp^2}{\sigma+ik_yn_0'}.
\label{eq:eigen_phase}
\end{equation}
For $\sigma\ll |k_yn_0'|$ and unstable modes with $\mathrm{Im}(\lambda)$ having the same sign as $k_yn_0'$, this reduces to
\begin{equation}
|\alpha|\approx\arctan\frac{\gamma+\sigma+D_nk_\perp^2}{\omega}.
\label{eq:phase_approx}
\end{equation} 

In DW-dominated turbulence, the oscillation frequency exceeds the growth rate, as shown in Fig.~\ref{fig:regime}(a). The fastest-growing modes at $g=0$ exhibit a small cross-phase of $\NumLinPhaseDW$ rad. Density maxima therefore tend to coincide with potential extrema, resulting in a monopolar potential and a single rotating vortex around the blob \citep{CaoQi2023}. In contrast, IC modes grow faster relative to their oscillation frequency, and the cross-phase approaches $\pi/2$. Curvature-driven charge separation produces a dipolar potential, resulting in two counter-rotating vortices on opposite sides of the blob \citep{Krasheninnikov2001,DIppolito2011}. The same trend is observed in saturated turbulence, where the cross-phase increases towards $\pi/2$ as $f_I$ increases, as shown in Fig.~\ref{fig:regime}(c).

The difference between these two flow structures can also be understood from the vorticity equation. For equal sheath coefficients, neglecting time dependence, advection and diffusion compared with the sheath and curvature terms, Eq.~\eqref{eq:w} reduces to
\begin{equation}
\phi\approx n+\frac{g}{\sigma}\,\partial_yn,
\label{eq:sheath_balance}
\end{equation}
for the poloidally varying components. The first term produces a monopolar potential associated with plasma rotation, while the second term produces a dipolar potential associated with radial propagation. The relative amplitude of the dipolar to monopolar components scales as $g/(\sigma\ell)$, where $\ell$ is the blob radius. For an isolated symmetric blob, the monopolar component generates rotation without net radial propagation, whereas the dipolar component drives outward motion.

\begin{figure}[hbtp]
\centering
\includegraphics[width=\textwidth]{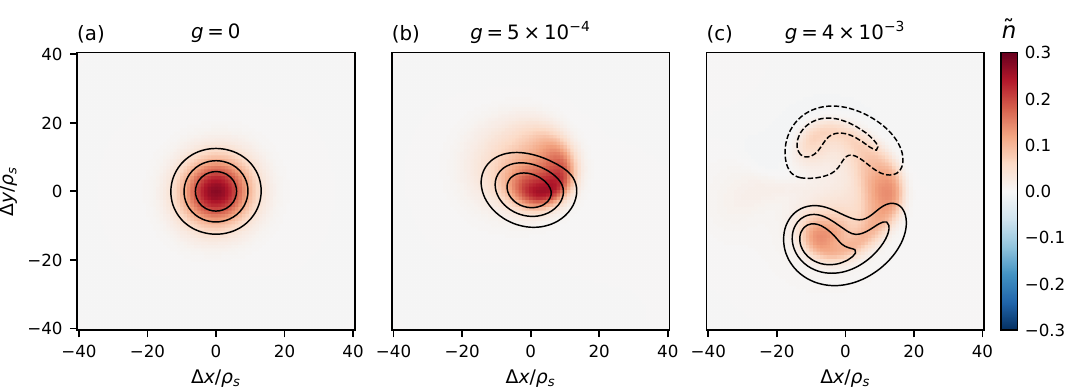}
\caption{Evolution of isolated density blobs for three values of curvature drive $g$, with an initial Gaussian profile of amplitude $0.5$ and standard deviation $5\rho_s$ and $\sigma=6.1\times10^{-5}$, at $t\Omega_i=1000$. Colors represent density fluctuations, and contours indicate the electrostatic potential, with dashed contours denoting negative values.}
\label{fig:structure}
\end{figure}

Figure~\ref{fig:structure} illustrates these mechanisms for isolated blobs with different values of curvature drive. At $g=0$, the monopolar potential generates rotation without radial propagation, as shown in Fig.~\ref{fig:structure}(a). Increasing $g$ leads to the formation of a dipolar potential, driving outward propagation and deformation of the blob into a mushroom-shaped structure, as shown in Figs.~\ref{fig:structure}(b, c).

\subsection{Pattern motion and plasma retention}
\label{sec:pattern}
The propagation of a density blob can differ from the $E\times B$ motion of the plasma it contains. Let $B(t)$ denote the detected blob region, tracked through splitting and merging events, and $A(t)$ the region occupied by the fluid elements initially within the blob. The evolution of $A(t)$ is obtained using passive tracers initialized inside the blob at time $t_0$ and advected according to $d\mathbf X/dt=\vE(\mathbf X,t)$. While the pattern lifetime $\tau_P$ measures how long the density structure persists, the fraction of its initial fluid elements remaining within the blob is defined as
\begin{equation}
R(t)=\frac{|A(t)\cap B(t)|}{|A(t)|},
\label{eq:overlap_fractions}
\end{equation}
where $|\cdot|$ denotes area. Since the $E\times B$ flow is incompressible, the area of $A(t)$ is conserved. This definition is similar to the coherence ratio used in studies of material sets \citep{Froyland2013,Hadjighasem2017} and allows us to distinguish the persistence of density blobs from the retention of their initial plasma. The half-retention time $\tau_R$ is defined by $R(t_0+\tau_R)=1/2$.

The passive tracers follow only the $E\times B$ flow and are unaffected directly by diffusion, sheath losses and particle sources. Plasma retention therefore measures how much of the initially enclosed fluid remains within a blob, rather than the number of particles retained. The radial diffusion length over $\tau_R$, estimated as $(2D_n\tau_R)^{1/2}$, is $\NumDiffLenDW\rho_s$ and $\NumDiffLenIC\rho_s$ in DW- and IC-dominated turbulence, respectively, both smaller than the median blob radii of $\NumRetLMed\rho_s$. However, diffusion can still affect retention by changing the density distribution and hence the blob boundaries.

We consider two mechanisms that can reduce plasma retention. First, a density blob can propagate relative to the plasma it contains. Let $\mathbf c$ denote the blob propagation velocity and $\bar{\mathbf v}_B$ the mean $E\times B$ velocity within the blob. For a blob of radius $\ell$, the characteristic timescale associated with their relative motion is
\begin{equation}
\tau_{\rm slip}=\frac{\ell}{|\mathbf c-\bar{\mathbf v}_B|},
\label{eq:tauslip}
\end{equation}
which we refer to as the slip time. In DW-dominated turbulence, the relative motion between density patterns and plasma is expected to be comparable to the drift-wave phase velocity \citep{HasegawaWakatani1983}. In IC-dominated turbulence, the curvature-driven dipolar flow transports the density blob and its plasma outward, reducing their relative motion.

Second, the surrounding turbulent flow stretches the plasma into thin filaments, where diffusion smooths density gradients and modifies the blob boundary. For a constant stretching rate $\varepsilon$, the filament width decreases as $\ell e^{-\varepsilon t}$ until it reaches the Batchelor scale $(D_n/\varepsilon)^{1/2}$ \citep{Ranz1979,Villermaux2019}. The corresponding mixing time is estimated as
\begin{equation}
\tau_{\rm mix}
=\frac{\ln\max(\varepsilon\ell^2/D_n,e)}{2\varepsilon},
\label{eq:taumix}
\end{equation}
where $e$ is Euler's number and $\varepsilon=s/2$, with $s$ the rms strain rate in a ring of width $\ell$ around the blob. The stretching rate is related to the short-time limit of the finite-time Lyapunov exponent (FTLE) \citep{Nolan2020}, introduced in Section~\ref{sec:methods}. The lower bound in the logarithm prevents the mixing time from vanishing when the initial filament width approaches the Batchelor scale.

Assuming that plasma exchange due to relative pattern motion and strain--diffusion mixing can be treated as independent processes, we obtain a model estimate of the half-retention time
\begin{equation}
\tau_R^{\rm model}
=\left(\tau_{\rm slip}^{-1}
+\tau_{\rm mix}^{-1}\right)^{-1},
\label{eq:taumodel}
\end{equation}
without introducing fitted coefficients. Relative pattern motion is expected to play an important role in plasma exchange in DW-dominated turbulence, whereas mixing due to strain and diffusion is expected to become more important in IC-dominated turbulence.

\begin{figure}[hbtp]
\centering
\includegraphics[width=\textwidth]{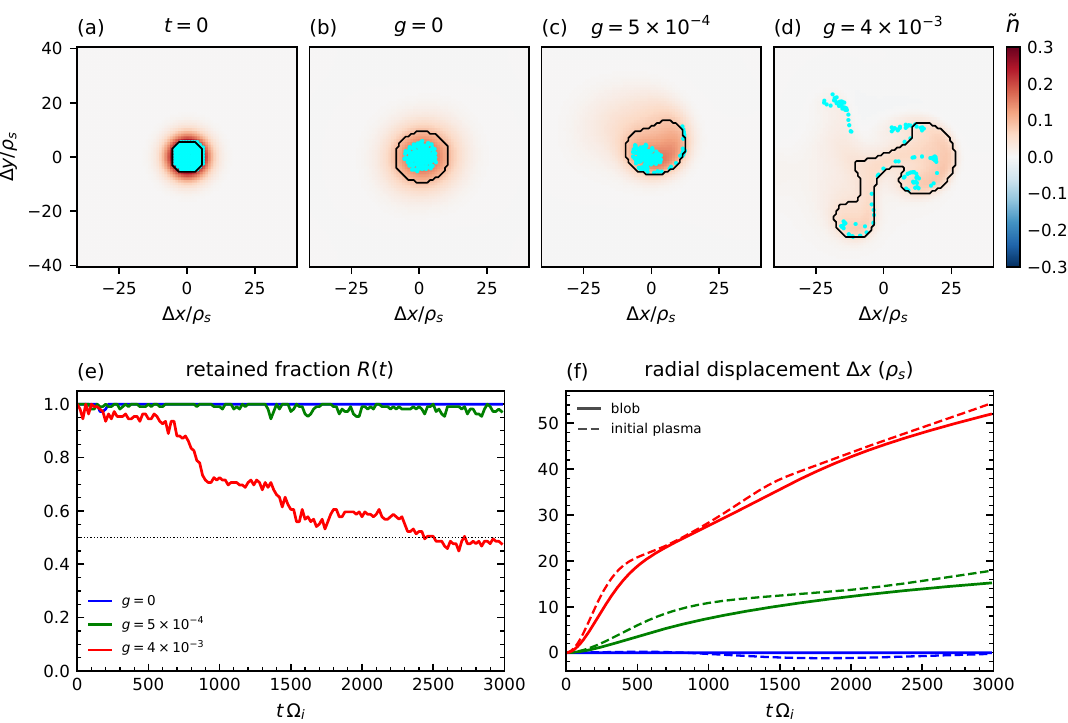}
\caption{Plasma retention in the isolated blobs of Fig.~\ref{fig:structure}. (a) Initial density fluctuation $\tilde n$, common to all values of $g$. (b--d) Density fluctuations at $t\Omega_i=2000$ for $g=0$, $5\times10^{-4}$ and $4\times10^{-3}$, respectively. Black contours indicate the detected density blobs ($\tilde n$ above half its maximum), and cyan markers indicate the initially enclosed fluid elements. (e) Retained fraction $R(t)$ defined in Eq.~\eqref{eq:overlap_fractions}. (f) Radial displacement of the density blob (solid) and its initial plasma (dashed).}
\label{fig:blobret}
\end{figure}

Figure~\ref{fig:blobret} illustrates plasma retention in the isolated blobs. At $g=0$, the blob rotates without radial propagation and retains its initial plasma, as shown in Figs.~\ref{fig:blobret}(a, b). Increasing the curvature drive leads to outward propagation and deformation of the blob, leaving part of its initial plasma behind, as shown in Fig.~\ref{fig:blobret}(d). At $g=4\times10^{-3}$, the density blob and its initial plasma move outward by $\NumIsoDxBlob\rho_s$ and $\NumIsoDxPlasma\rho_s$, respectively, at $t\Omega_i=3000$. Despite their comparable radial displacement, the retained fraction decreases to $\NumIsoROne$ at $t\Omega_i=1000$ and reaches one half after $\NumIsoTauR\,\Omega_i^{-1}$, as shown in Figs.~\ref{fig:blobret}(e, f). This retention time is much longer than the median half-retention time of $\NumExTauAbsIC\,\Omega_i^{-1}$ in IC-dominated turbulence, indicating that the surrounding turbulent flow enhances plasma exchange.

\subsection{Density evolution and radial flux}
\label{sec:budgettheory}
Along the $E\times B$ trajectories, the plasma density changes due to diffusion, sheath response and particle sources. In addition, the density fluctuation $\tilde n=n-\bar n$ changes as the plasma moves across the mean density gradient. Since the mean profile $\bar n(x)$ is stationary, Eq.~\eqref{eq:n} gives the evolution of $\tilde n$ along a plasma trajectory, with $d/dt=\partial_t+\vE\cdot\nabla$, as
\begin{equation}
\frac{d\tilde n}{dt}
=\frac{dn}{dt}-v_{E,x}\partial_x\bar n
=\underbrace{D_n\nabla_\perp^2n}_{\rm diffusion}
+\underbrace{(-\sigma_{nn}n+\sigma_{n\phi}\phi)}_{\rm sheath}
+\underbrace{\mathcal S}_{\rm source}-
\underbrace{v_{E,x}\partial_x\bar n}_{\rm mean\ gradient}.
\label{eq:budget}
\end{equation}
For a negative mean density gradient ($\partial_x\bar n<0$), outward plasma motion increases $\tilde n$ even if the plasma density itself remains unchanged. In contrast, diffusion directly modifies the plasma density, particularly in thin filaments formed by the turbulent flow.

The Lagrangian flux, the time-averaged radial fluctuation flux along a plasma trajectory over a time interval $T$, is defined as
\begin{equation}
\Gamma_L=\frac{1}{T}\int_{t_0}^{t_0+T}
\tilde n(\mathbf X(t),t)
v_{E,x}(\mathbf X(t),t)\,dt.
\label{eq:trajflux}
\end{equation}
Writing $\tilde n(t)\equiv\tilde n(\mathbf X(t),t)$ and $v_{E,x}\equiv v_{E,x}(\mathbf X(t),t)$ along the trajectory and using the net radial displacement $\Delta x=\int_{t_0}^{t_0+T}v_{E,x}\,dt$, we rewrite Eq.~\eqref{eq:trajflux} as
\begin{equation}
\Gamma_L=\frac{\tilde n(t_0)\Delta x}{T}
+\frac{1}{T}\int_{t_0}^{t_0+T}
\left[\tilde n(t)-\tilde n(t_0)\right]v_{E,x}\,dt.
\label{eq:flux_decomposition}
\end{equation}
The first term estimates the radial flux from the radial displacement, assuming that the initial density fluctuation is conserved along the trajectory \citep{Taylor1922,AbernatheyHaller2018}. The second term accounts for changes in the density fluctuation during plasma motion. This decomposition allows us to assess whether radial transport can be estimated from plasma displacement alone or whether density evolution along trajectories must also be taken into account.

\section{Simulations and diagnostics}\label{sec:methods}
A parameter scan is carried out by varying the curvature drive $g\in\{0,\,1.25,\,2.5,\,5,\,10,\,20,\,40\}\times10^{-4}$ and the sheath coefficient $\sigma\in\{1.5,\,3,\,6.1,\,12,\,24\}\times10^{-5}$. The simulations are performed on a $512^2$ grid with $L_x=L_y=512\rho_s$, $D_n=D_\phi=10^{-2}$ and a density source amplitude of $10^{-3}$. All simulations are evolved until a statistically steady state is reached. The analysis includes $\NumNGrid$ simulations from the parameter scan and $\NumNControls$ additional IC-only simulations with $f_I=1$.

For the Lagrangian analysis, seven simulations spanning $0\le f_I\le1$, including one IC-only simulation, are restarted with $512^2$ passive tracers. The tracers are advected by the $E\times B$ flow and advanced together with the fluid equations using a fourth-order Runge--Kutta scheme. The tracers are followed over six consecutive time intervals, each of duration $4\tau_e$. At the beginning of each interval, the tracers are redistributed uniformly. Here, $\tau_e=1/W_{\rm rms}$ is the eddy turnover time, with $W_{\rm rms}$ the rms vorticity in the analysis region. The tracers follow fluid elements without undergoing diffusion or sheath losses, while the density along their trajectories evolves through diffusion, sheath response and particle sources.

All structures are detected within a radial region where the normalized mean density $(\bar n-n_{\min})/(n_{\rm src}-n_{\min})$ lies between $0.1$ and $0.5$. Here, $n_{\rm src}$ is the mean density at the source and $n_{\min}$ is its minimum on the side where the density decreases outward. Following previous SOL studies \citep{Lim2026}, density blobs are identified as connected regions satisfying $\tilde n>\kappa\tilde n_{\rm rms}(x)$, where $\kappa=2.5$ is the detection threshold and $\tilde n_{\rm rms}(x)$ is the poloidal standard deviation of density fluctuations. Only structures with an area of at least $4\rho_s^2$ are considered. Density holes are identified using the opposite threshold, $\tilde n<-\kappa\tilde n_{\rm rms}(x)$.

The Okubo--Weiss criterion distinguishes rotation-dominated from strain-dominated regions of the instantaneous flow \citep{Okubo1970,Weiss1991,IsernFontanet2003}. For the $E\times B$ flow, the Okubo--Weiss parameter is defined as
\begin{equation}
Q=4(\phi_{xy}^2-\phi_{xx}\phi_{yy}),
\label{eq:ow_symmetry}
\end{equation}
where subscripts denote spatial derivatives. Vortex cores are identified as connected regions satisfying $Q<-q_0Q_{\rm rms}(x)$, where $q_0=0.2$ and $Q_{\rm rms}(x)$ is the poloidal standard deviation of $Q$. Although negative values of $Q$ indicate rotation-dominated flow, vortices detected at a given time do not necessarily retain plasma as the flow evolves \citep{Kadoch2022,Bos2008,CaoQi2023}.

\begin{figure}[hbtp]
\centering
\includegraphics[width=\textwidth]{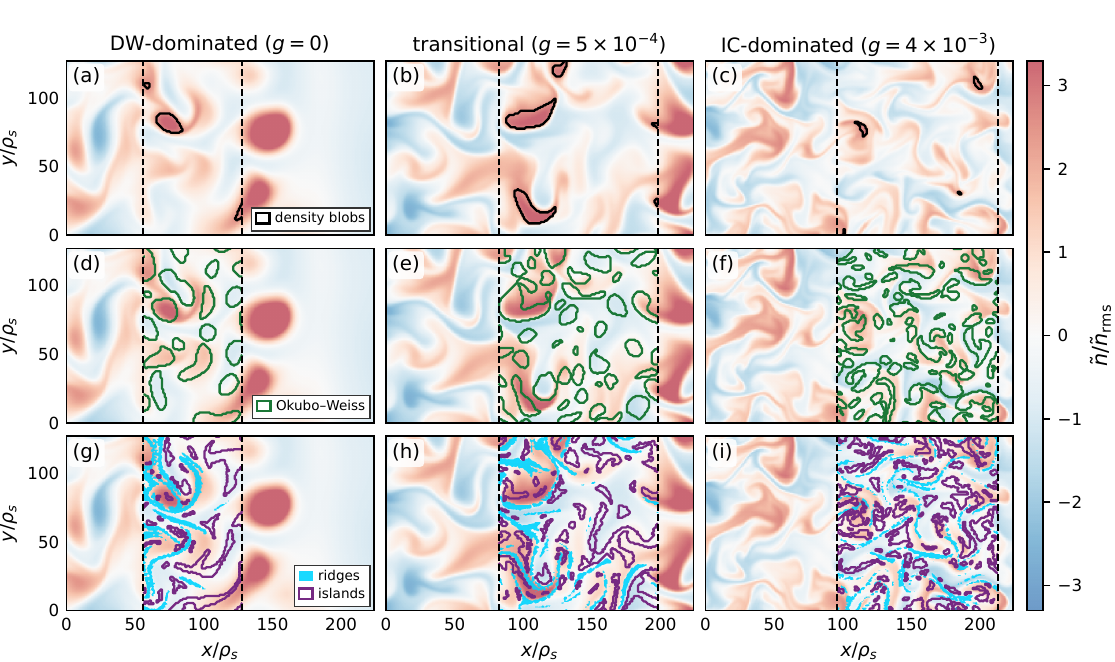}
\caption{Density fluctuations and detected structures in three representative turbulence regimes. (a--c) Density blobs (black). (d--f) Okubo--Weiss vortex cores (green). (g--i) FTLE ridges (cyan) and low-FTLE islands (purple). Colors represent $\tilde n/\tilde n_{\rm rms}$, and dashed lines indicate the boundaries of the analysis region. The density source is centered at $x=0$.}
\label{fig:detgrid}
\end{figure}

The FTLE measures how rapidly neighboring fluid elements separate over a time interval $T$ \citep{Shadden2005}. It is defined as
\begin{equation}
\Lambda_T(\mathbf x_0)=
\frac{1}{2|T|}\ln\mu_{\max}(\mathsf C),
\end{equation}
where $\mu_{\max}$ is the largest eigenvalue of the tensor $\mathsf C=J^{\mathsf T}J$, which describes the deformation of fluid elements, and $J$ is the Jacobian of the flow map. Unlike the Okubo--Weiss parameter, the FTLE accounts for the time evolution of the flow \citep{Shadden2005,Haller2016LAVD}. Regions with high FTLE values indicate strong stretching and may be associated with transport barriers \citep{Padberg2007,Haller2015,Hadjighasem2017}. We evaluate the backward FTLE over $4\tau_e$. Regions containing the highest $10\%$ of FTLE values are used as an approximation of FTLE ridges, while those containing the lowest $20\%$ are identified as weakly stretched islands.

Rotationally coherent vortices are identified with the Lagrangian-averaged vorticity deviation (LAVD) \citep{Haller2016LAVD,AbernatheyHaller2018}, which measures how much a plasma element rotates relative to its surroundings
\begin{equation}
\mathrm{LAVD}_{t_0}^{t_0+T}(\mathbf x_0)
=\int_{t_0}^{t_0+T}
|W(\mathbf X(t),t)-\overline W(t)|\,dt,
\end{equation}
where $\overline W(t)$ is the mean vorticity sampled by tracers initially distributed within the analysis region. Vortices are identified by nearly convex closed LAVD contours surrounding individual maxima, evaluated over $T=4\tau_e$. Unlike density thresholding, the flow-based detection methods do not distinguish density excesses from deficits, which propagate in opposite radial directions under curvature drive, as discussed in Section~\ref{sec:flowtheory}.

Figure~\ref{fig:detgrid} shows the density fluctuations and detected structures in three representative simulations at $\sigma=6.1\times10^{-5}$, corresponding to DW-dominated ($g=0$, $f_I=\NumOverviewfIDW$), transitional ($g=5\times10^{-4}$, $f_I=\NumOverviewfIMIX$) and IC-dominated ($g=4\times10^{-3}$, $f_I=\NumOverviewfIIC$) turbulence. While density thresholding identifies regions of enhanced density, the Okubo--Weiss criterion identifies rotation-dominated vortex cores, and the FTLE identifies regions of strong and weak stretching. These detection methods identify different types of structures, whose propagation, plasma retention and radial transport are compared in the following sections.

For each detected blob $B$, we evaluate its effective radius $\ell=\sqrt{|B|/\pi}$, mean density fluctuation $\tilde n_B$ and mean $E\times B$ velocity $\bar{\mathbf v}_B$. Blobs detected at successive times separated by $\NumTrackDt\tau_e$ are considered part of the same structure if their overlap exceeds $30\%$ of the smaller blob area. This allows us to track blobs through splitting and merging events. By following the tracers initially inside each blob, we determine the retained fraction $R(t)$ and half-retention time $\tau_R$, as defined in Section~\ref{sec:pattern}.
\section{Numerical results}\label{sec:results}
We first compare density fluctuations and the motion of detected structures across the DW--IC transition. We then use Lagrangian tracers to investigate how long density blobs retain their initial plasma and how far they transport it. Finally, we quantify the radial flux carried by retained and newly entrained plasma and examine the mechanisms governing plasma retention.

\subsection{Fluctuations and structure motion}\label{sec:blobstats}
\begin{figure}[hbtp]
\centering
\includegraphics[width=\textwidth]{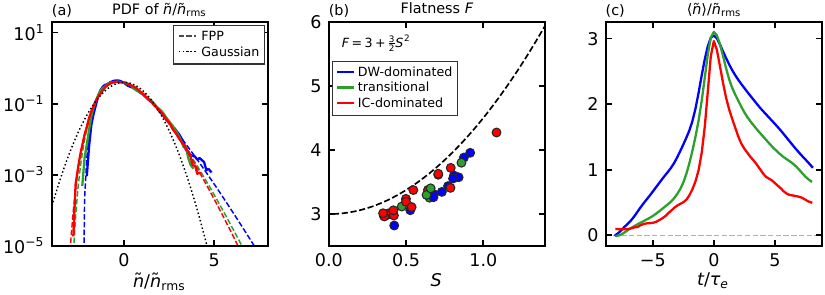}
\caption{Density fluctuation statistics. (a) Probability density functions (PDFs) of $\tilde n/\tilde n_{\rm rms}$ in the three representative states, with FPP (dashed) and Gaussian (dotted) references. (b) Flatness versus skewness, with one point per run averaged over the analysis region and colored by turbulence regime, and the FPP relation (dashed). (c) Average waveform of peaks above $2.5\tilde n_{\rm rms}$.}
\label{fig:fluct}
\end{figure}

Before examining individual blobs, we compare the statistical properties of density fluctuations across the DW--IC transition. Figure~\ref{fig:fluct} shows intermittent density fluctuations with positive skewness in all three representative states. The skewness decreases weakly with $f_I$, with medians of $S=\NumFsSMedDW$, $\NumFsSMedMIX$ and $\NumFsSMedIC$ in DW-dominated, transitional and IC-dominated turbulence, respectively. The Gamma-like probability distributions and the asymmetric burst waveforms are consistent with the filtered Poisson process (FPP) model \citep{Garcia2012,TheodorsenGarcia2017,Garcia2013}. The flatness increases quadratically with skewness, consistent with the FPP relation $F=3+\tfrac32 S^2$. These statistical properties characterize the intermittency of density fluctuations but do not determine whether blobs retain and transport their initial plasma.

\begin{figure}[hbtp]
\centering
\includegraphics[width=0.8\textwidth]{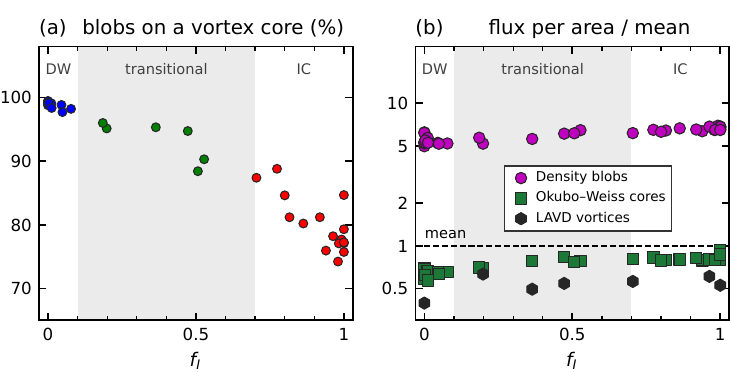}
\caption{Comparison of density blobs and flow-selected vortices. (a) Percentage of density blobs overlapping at least one Okubo--Weiss core, colored by turbulence regime. (b) Radial flux share divided by area share for density blobs, Okubo--Weiss cores and LAVD vortices, with unity indicating the mean flux over the analysis region. Each point represents one simulation, with shaded regions indicating transitional turbulence.}
\label{fig:detcomp}
\end{figure}

To examine whether the flow structure of the isolated blobs in Fig.~\ref{fig:structure} persists in turbulence, Fig.~\ref{fig:detcomp}(a) shows the percentage of density blobs overlapping at least one Okubo--Weiss core. In DW-dominated turbulence, $\NumOnCoreDW\%$ of density blobs overlap a vortex core. This percentage decreases with increasing $f_I$, to $\NumOnCoreMIX\%$ in transitional and $\NumOnCoreIC\%$ in IC-dominated turbulence. To estimate the overlap expected by chance, we shift the blob outlines poloidally by $L_y/2$ while keeping the vortex cores fixed. The resulting overlap of $\NumOnCoreShiftAll\%$ is comparable to that observed in IC-dominated turbulence. These results are consistent with the change in density--potential cross-phase discussed in Section~\ref{sec:flowtheory}. DW blobs are closely associated with individual vortex cores, whereas IC blobs are not.

The contribution of detected structures to radial transport also depends on the detection method. As shown in Fig.~\ref{fig:detcomp}(b), the radial flux per unit area within density blobs exceeds the mean flux over the analysis region by factors of $\NumFluxConcDW$ and $\NumFluxConcIC$ in DW- and IC-dominated turbulence, respectively. In contrast, Okubo--Weiss cores and LAVD vortices carry less radial flux per unit area than this mean. For LAVD vortices, the flux is evaluated within vortex boundaries advected by the $E\times B$ flow. These results are consistent with observations of rotationally coherent vortices in ocean flows \citep{AbernatheyHaller2018}.

\begin{figure}[hbtp]
\centering
\includegraphics[width=\textwidth]{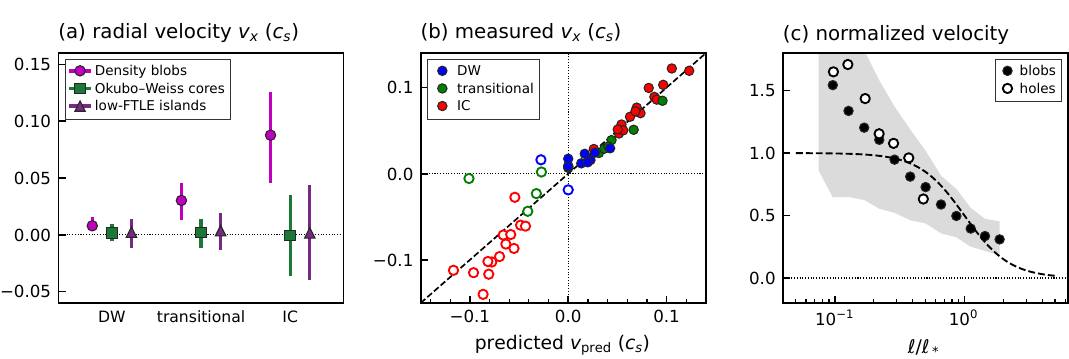}
\caption{Radial velocities of detected structures. (a) Median radial velocities and interquartile ranges of density blobs, Okubo--Weiss cores and low-FTLE islands in the three representative states. (b) Comparison of measured and predicted median velocities of blobs (filled symbols) and holes (open symbols). Colors indicate turbulence regimes, and the dashed line marks equality. (c) Normalized radial velocity $v_x\operatorname{sign}(\tilde n_B)/(C_vv_{\rm in})$ as a function of normalized blob radius $\ell/\ell_*$. Symbols indicate median values, and the shaded region shows the interquartile range for blobs. The dashed curve shows the theoretical prediction from Eq.~\eqref{eq:vpred}.}
\label{fig:scaling}
\end{figure}

We next compare the radial velocities of structures identified by the different detection methods. Figure~\ref{fig:scaling}(a) shows that the median radial velocity of density blobs increases from $\NumBSVxOneDW c_s$ in DW-dominated turbulence to $\NumBSVxOneIC c_s$ in IC-dominated turbulence. In contrast, Okubo--Weiss cores and low-FTLE islands have median radial velocities close to zero.

To interpret the radial velocities of density blobs, we combine the inertial and sheath-limited velocity scalings \citep{Myra2006,Garcia2009,KubeGarcia2011,Omotani2016},
\begin{equation}
v_{\rm pred}=C_v\operatorname{sign}(\tilde n_B)
\frac{\sqrt{g|\tilde n_B|\ell}}
{1+(\ell/\ell_*)^{5/2}},
\label{eq:vpred}
\end{equation}
where $\ell_*=(g|\tilde n_B|/\sigma^2)^{1/5}$ is the crossover radius and $C_v=\NumScC$ is a fitted coefficient. For $\ell\ll\ell_*$, the velocity follows the inertial scaling $v_{\rm in}=\sqrt{g|\tilde n_B|\ell}$, whereas $\ell\gg\ell_*$ gives the sheath-limited scaling $g|\tilde n_B|/(\sigma\ell^2)$.

Figure~\ref{fig:scaling}(b) shows that the scaling captures the median velocities of blobs and holes across the simulations, with an rms deviation of $\NumScRmsPct\%$. However, most blobs lie in the inertial regime ($\ell\lesssim\ell_*$), and the agreement for individual blobs is poor, with correlation coefficients of $\NumScCorr$. Some small blobs propagate faster than predicted by the inertial scaling, possibly due to the surrounding turbulent flow, as shown in Fig.~\ref{fig:scaling}(c). Thus, the scaling captures the overall trend across turbulence regimes but does not reliably predict individual blob velocities. Whether the plasma inside blobs moves with the density pattern remains an open question.

\subsection{Pattern persistence and plasma retention}\label{sec:retention}
\begin{figure}[hbtp]
\centering
\includegraphics[width=\textwidth]{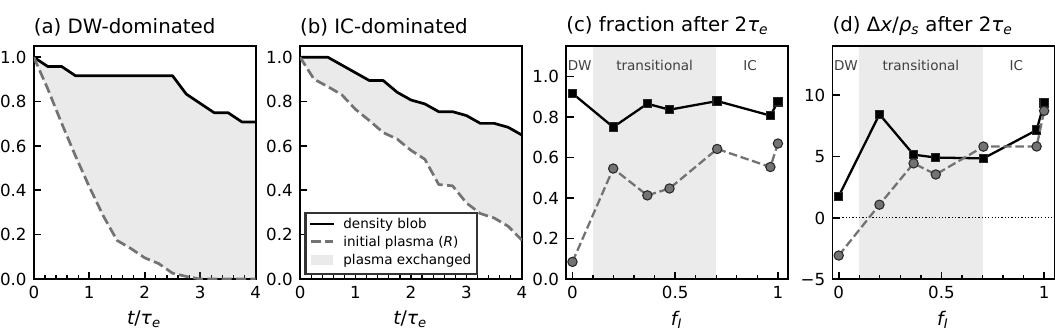}
\caption{Persistence of density blobs and retention of their initial plasma. (a, b) Fraction of detectable blobs (solid) and retained plasma fraction $R(t)$ (dashed) in DW- and IC-dominated turbulence. The shaded area indicates the difference between the two fractions. (c) Fraction of persistent blobs and blobs retaining at least half their initial plasma after $2\tau_e$. (d) Radial displacement of density blobs and their initial plasma over $2\tau_e$. The point at $f_I=1$ represents the IC-only simulation.}
\label{fig:retention}
\end{figure}

To distinguish density-pattern propagation from plasma transport, we follow the plasma initially enclosed by detected blobs. Figures~\ref{fig:retention}(a, b) show that the retained plasma fraction decreases faster than the fraction of persistent density structures in both DW- and IC-dominated turbulence. Most tracked density structures remain detectable after $4\tau_e$ when splitting and merging events are included.

The median half-retention time $\tau_R$ increases from $\NumRetTauRDW\tau_e$ in DW-dominated turbulence to $\NumRetTauRMix\tau_e$ and $\NumRetTauRIC\tau_e$ in transitional and IC-dominated turbulence, respectively. After $2\tau_e$, only $\NumRetKeptDW\%$ of DW blobs retain half their initial plasma, as shown in Fig.~\ref{fig:retention}(c). Extending the tracking interval to $12\tau_e$ confirms this trend.

The difference between the turbulence regimes is further illustrated by the radial displacements in Fig.~\ref{fig:retention}(d). Over $2\tau_e$, DW blobs move outward by $\NumExdxptwoDW\rho_s$, while their initial plasma moves inward by $\NumExdxmtwoDWAbs\rho_s$. In contrast, IC blobs and their initial plasma both move outward by $\NumExdxptwoIC\rho_s$ and $\NumExdxmtwoIC\rho_s$, respectively. Thus, DW blobs propagate through the plasma, whereas IC blobs carry part of their initial plasma outward while exchanging plasma with their surroundings.

\begin{figure}[hbtp]
\centering
\includegraphics[width=\textwidth]{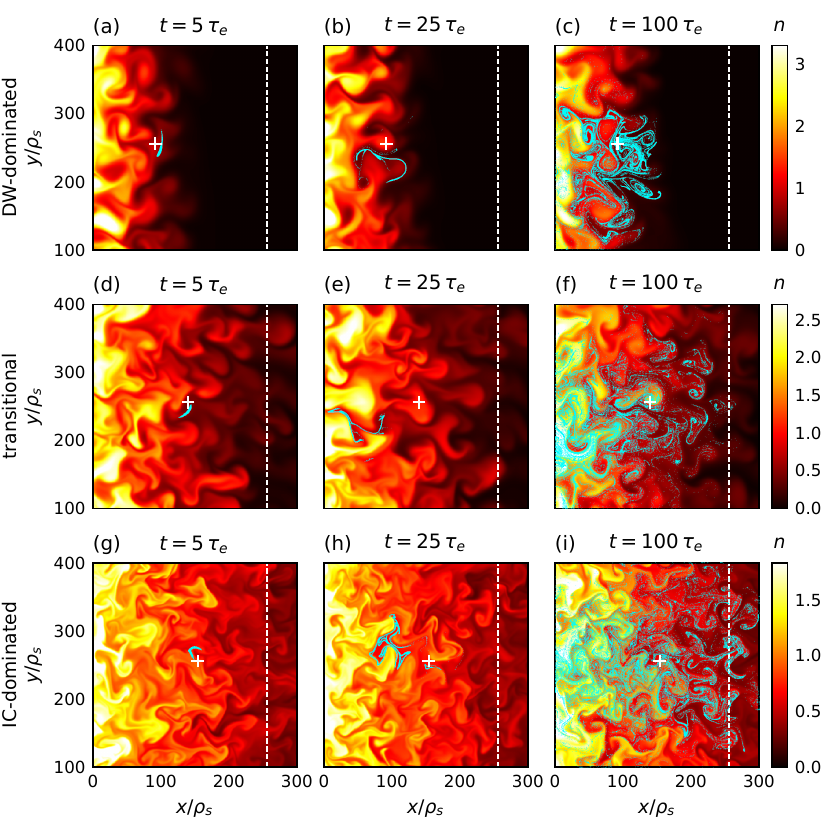}
\caption{Evolution of $\NumPRNTracers$ passive tracers (cyan) released at the center of the analysis region (white cross). The background shows the plasma density $n$, with a separate color scale for each row. The columns correspond to $5\tau_e$, $25\tau_e$ and $100\tau_e$ after release, and the rows correspond to DW-dominated, transitional and IC-dominated turbulence. The vertical dashed line marks $x=L_x/2$.}
\label{fig:pointrelease}
\end{figure}

The limited plasma retention within individual blobs does not prevent radial transport over longer timescales. Figure~\ref{fig:pointrelease} shows the evolution of a localized cloud of passive tracers in the three representative states. The $E\times B$ flow stretches the tracer cloud into thin filaments, which progressively spread throughout the plasma. In DW-dominated turbulence, the tracers spread mainly in the poloidal direction and remain inside the radial midpoint over the tracking interval. In contrast, a substantial fraction crosses the radial midpoint in transitional and IC-dominated turbulence. These results illustrate outward plasma spreading over timescales much longer than the retention time of individual blobs.

\subsection{Density evolution and radial flux}
\label{sec:budgetres}
\begin{figure}[hbtp]
\centering
\includegraphics[width=\textwidth]{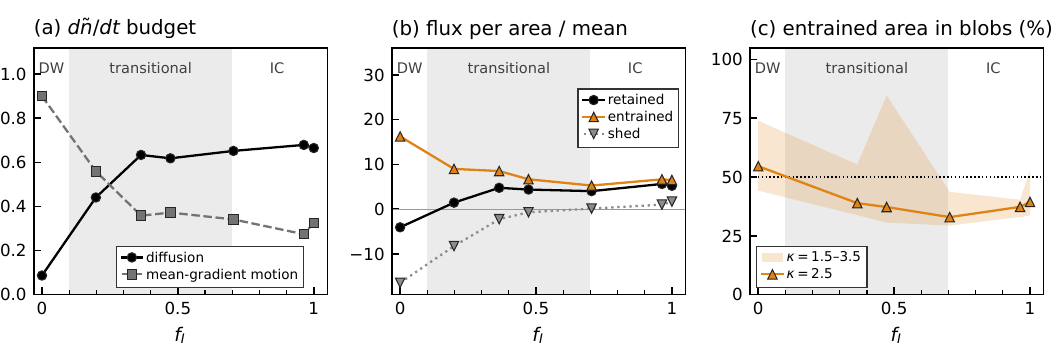}
\caption{Density evolution and radial flux as functions of $f_I$. (a) Contributions of diffusion ($D_n\nabla_\perp^2 n$) and motion across the mean density gradient ($-v_{E,x}\partial_x\bar n$), evaluated using Eq.~\eqref{eq:rj}. (b) Radial flux per unit area of retained, newly entrained and shed plasma, normalized to the mean flux over the analysis region. Negative values indicate inward flux. (c) Fraction of the blob area classified as newly entrained plasma. Triangles indicate $\kappa=2.5$, and the shaded band covers $\kappa=1.5$--$3.5$. The state at $f_I=\NumRidgeEdgeLowfI$ is omitted because few blobs are detected. The dotted line in (c) marks one half. Grey shading indicates transitional turbulence.}
\label{fig:budget}
\end{figure}

Radial plasma transport depends on both plasma displacement and the evolution of the density fluctuation $\tilde n$. As discussed in Section~\ref{sec:budgettheory}, the density fluctuation $\tilde n$ changes through diffusion, sheath response, particle sources and motion across the mean density gradient. To quantify these contributions, we integrate each term of Eq.~\eqref{eq:budget} along tracer trajectories over $4\tau_e$ and evaluate
\begin{equation}
r_j=\frac{\mathrm{cov}(I_j,\Delta\tilde n)}{\mathrm{var}(\Delta\tilde n)},
\label{eq:rj}
\end{equation}
where $I_j$ is the integrated contribution of term $j$ and $\Delta\tilde n$ is the total change in $\tilde n$. The covariance and variance are evaluated over all tracers. As shown in Fig.~\ref{fig:budget}(a), motion across the mean density gradient dominates in DW-dominated turbulence, contributing $\NumBudGradShareDW$ compared with $\NumBudDiffShareDW$ from diffusion. In contrast, diffusion dominates for $f_I>0.3$, contributing $\NumBudDiffShare$.

To examine how plasma exchange contributes to radial transport, we classify the plasma according to its location relative to density blobs. A cell inside a blob is classified as retained plasma if at least half of its tracers were inside any detected blob one eddy time earlier and as newly entrained plasma otherwise. Outside blobs, the same criterion identifies shed plasma, with the remaining cells classified as density holes or background plasma. The radial flux of each class is
\begin{equation}
\Gamma_j(x)=\langle\mathbf{1}_j\tilde n v_{E,x}\rangle_{y,t},
\label{eq:flux_partition}
\end{equation}
where $\mathbf{1}_j$ selects class $j$ and $\langle\cdot\rangle_{y,t}$ denotes poloidal and time averaging. The five contributions sum to the total radial flux $\Gamma=\langle\tilde n v_{E,x}\rangle_{y,t}$. Their relative contributions are compared using $(\Gamma_j/A_j)/(\Gamma/A)$, where $A_j$ and $A$ are the areas of class $j$ and the analysis region, respectively, and the fluxes are integrated over the analysis region. Figure~\ref{fig:budget}(b) shows that both retained and newly entrained plasma carry outward flux per unit area several times larger than the mean flux over the analysis region for $f_I>0.3$. In DW-dominated turbulence, newly entrained plasma carries outward flux, while retained and shed plasma carry inward flux.

Figure~\ref{fig:budget}(c) shows substantial plasma exchange in all turbulence regimes. Newly entrained plasma occupies $\NumEntrAreaDW\%$ of the blob area in DW-dominated turbulence and $\NumEntrAreaRest\%$ for $f_I>0.3$. For $f_I>0.3$, newly entrained plasma accounts for $\NumFpEntrShare\%$ of the blob-associated radial flux at $\kappa=2.5$, compared with $\NumFpEntrShareKlo\%$ and $\NumFpEntrShareKhi\%$ at $\kappa=1.5$ and $3.5$, respectively. The state at $f_I=\NumRidgeEdgeLowfI$ is excluded because few blobs are detected. Despite the threshold dependence, these results show that a substantial fraction of blob-associated transport is carried by plasma entering blobs during their propagation.

\subsection{Predicting plasma retention}
\label{sec:criterion}
\begin{figure}[hbtp]
\centering
\includegraphics[width=0.82\textwidth]{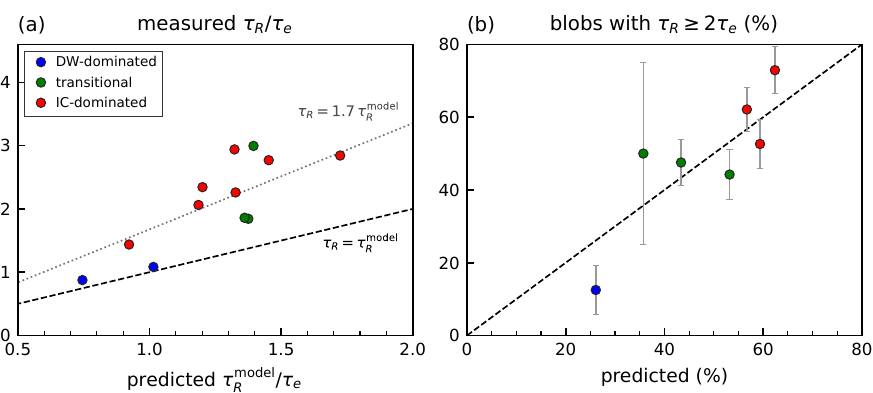}
\caption{Predicted and measured plasma retention. (a) Median half-retention time $\tau_R$ versus the model estimate $\tau_R^{\rm model}$, with the dotted line indicating a slope of $\NumThRatioMed$. (b) Measured versus predicted percentages of blobs satisfying $\tau_R\geq2\tau_e$. Each point represents one simulation, with error bars indicating binomial standard errors. Dashed lines indicate equality.}
\label{fig:criterion}
\end{figure}

We now examine whether plasma retention can be estimated from blob properties measured at detection. Figure~\ref{fig:criterion}(a) compares the measured half-retention time $\tau_R$ with the model estimate $\tau_R^{\rm model}$ from Eq.~\eqref{eq:taumodel}. The model captures the regime dependence of plasma retention without fitted coefficients but underestimates retention times by a median factor of $\NumThRatioMed$.

We also consider a simpler empirical estimate based on the ratio of the advection time $\tau_{\rm adv}=\ell/V_{\rm rel}$ to the diffusion time $\tau_{\rm diff}=\ell^2/D_n$,
\begin{equation}
\frac{\tau_{\rm adv}}{\tau_{\rm diff}}=\frac{D_n}{\ell V_{\rm rel}},
\label{eq:timescale_groups}
\end{equation}
where $V_{\rm rel}=|\bar{\mathbf v}_B-\mathbf v_{\rm ring}|$ is the relative flow speed between the blob and its surroundings. Here, $\mathbf v_{\rm ring}$ is the mean $E\times B$ velocity within a ring of width $\ell$ around the blob, excluding other blobs.

A logistic function of $\ln(\tau_{\rm adv}/\tau_{\rm diff})$ is fitted to estimate the probability that a blob retains at least half its initial plasma for $2\tau_e$. Figure~\ref{fig:criterion}(b) compares the predicted and measured fractions of such blobs in each simulation. The empirical estimate agrees reasonably well with the measurements in transitional and IC-dominated turbulence but overestimates retention in DW-dominated turbulence. Since the fit uses the same seven simulations, this comparison does not provide an independent validation.

\section{Conclusions}\label{sec:discussion}
In the present work, we investigate plasma retention and radial transport within density blobs using Lagrangian tracers in two-dimensional, flux-driven TOKAM2D simulations ranging from DW- to IC-dominated turbulence. Density blobs remain detectable for several eddy times in both regimes, but their plasma retention and radial transport differ. In DW-dominated turbulence, the half-retention time is only $\NumRetTauRDW\tau_e$, and blobs propagate outward while their initial plasma moves inward. In IC-dominated turbulence, the half-retention time increases to $\NumRetTauRIC\tau_e$, and blobs carry their initial plasma outward by $\NumExdxmtwoIC\rho_s$ over $2\tau_e$. 

Density blobs carry more radial flux per unit area than the mean flux over the analysis region, while rotationally coherent vortices carry less, consistent with observations in ocean flows \citep{AbernatheyHaller2018}. For $f_I>0.3$, newly entrained plasma accounts for $\NumFpEntrShare\%$ of the blob-associated radial flux at $\kappa=2.5$, with a stronger threshold dependence in transitional turbulence. Along plasma trajectories, density fluctuations change mainly through motion across the mean density gradient in DW-dominated turbulence and through diffusion for $f_I>0.3$.

A reduced model combining relative pattern motion and mixing due to strain and diffusion captures the regime dependence of plasma retention without fitted coefficients but underestimates retention times by a median factor of $\NumThRatioMed$. An empirical estimate based on advection and diffusion times agrees reasonably well with the measured retention fractions in transitional and IC-dominated turbulence but overestimates retention in DW-dominated turbulence.

Overall, the persistence and outward propagation of density blobs do not necessarily imply retention and outward transport of their initial plasma. Estimates of plasma transport based solely on density-blob tracking should therefore be interpreted with care, particularly in DW-dominated turbulence.

The present study uses an isothermal, two-dimensional model with a linearized sheath response. Since the tracers follow only the $E\times B$ flow, plasma retention measures the retention of initially enclosed fluid elements rather than physical particles. The effects of flow shear \citep{Myra2013} and parallel dynamics \citep{Easy2014} remain to be investigated. Extending this analysis to three-dimensional SOL turbulence with temperature evolution and realistic magnetic geometry will help clarify the role of blobs in radial plasma transport and plasma-wall interactions.

\ack{This work was supported in part by the National Research Foundation (NRF), Singapore, through its core funding programme ``Fusion Science for Clean Energy'' under the Singapore Alliance with France for Fusion Energy (SAFE), and by the Ministry of Education (MOE), Singapore, through its Academic Research Fund (AcRF) Tier 1 Seed Funding Grant (RS38/24). Computational resources were provided in part by the National Supercomputing Centre (NSCC), Singapore, under Project 12003525.}

\section*{Author Declarations}
\subsection*{Conflict of Interest}
The authors have no conflicts to disclose.

\subsection*{Author Contributions}
\textbf{K. Lim}: Conceptualization (lead), Methodology (lead), Software (lead), Formal analysis (lead), Investigation (lead), Visualization (lead), Writing -- original draft (lead), Funding acquisition (lead), Project administration (lead).
\textbf{L. S. Chan}: Writing -- review \& editing (equal).
\textbf{F. Xing}: Writing -- review \& editing (equal).
\textbf{X. Garbet}: Writing -- review \& editing (equal).
\textbf{J. C. Huang}: Writing -- review \& editing (equal).
\textbf{K. Li}: Writing -- review \& editing (equal).
\textbf{H. Mao}: Writing -- review \& editing (equal).
\textbf{Z. Qu}: Writing -- review \& editing (equal).
\textbf{A. Shaa}: Writing -- review \& editing (equal).
\textbf{C. G. Wan}: Writing -- review \& editing (equal).
\textbf{Y. Zhang}: Writing -- review \& editing (equal).

\data{The data that support the findings of this study are available from the corresponding author upon reasonable request.}

\makeatletter
\immediate\write\@auxout{\string\citation{blobBibliographyControl}}
\makeatother
\bibliographystyle{aipnum4-2}
\bibliography{refs}

\end{document}